\pdfoutput=1
\documentclass[lettersize,journal]{IEEEtran}
\usepackage{amsmath,amssymb}
\usepackage{graphicx}
\usepackage{booktabs}
\usepackage{cite}
\usepackage[hidelinks]{hyperref}
\newcommand{\um}{\,$\mu$m}
\newcommand{\umm}{\,\mu\mathrm{m}}

\begin{document}

\title{Counter-Diabatic Waveguide Bends}

\author{Shuo-Yen Tseng%
\thanks{This work has been submitted to the IEEE for possible publication. Copyright may be transferred without notice, after which this version may no longer be accessible.}%
\thanks{This work was supported by the National Science and Technology Council, Taiwan, under Grant 114-2221-E-006-049-MY3, Grant 115-2640-E-005-001, and Grant 115-2640-E-005-002.}%
\thanks{The author is with the Department of Photonics, National Cheng Kung University, Tainan 701, Taiwan (e-mail: tsengsy@mail.ncku.edu.tw).}}

\markboth{}{Tseng: Counter-Diabatic Waveguide Bends}

\maketitle

\begin{abstract}
We propose a counter-diabatic (CD) design of sharp two-mode waveguide bends. In a bend, a change of the curvature couples the local modes, and we show that this coupling is canceled when the waveguide is displaced laterally from the reference path by an amount that follows the local curvature. The displacement is obtained in closed form from the derivatives of the local modes without numerical optimization, and it reduces to the well-known junction offset for a circular arc. For a 0.90-$\mu$m-wide silicon wire, three-dimensional finite-difference time-domain simulations of an Euler bend with the CD displacement show an inter-mode crosstalk below $-41.4$~dB and an excess loss below 0.012~dB for both modes over 1500--1600~nm at an effective radius of 5\um. The crosstalk is 15~dB lower than that of the Euler bend without the displacement. A circular bend with junction offsets, which is the abrupt limit of the rule, also reduces the crosstalk but loses up to 0.81~dB of the first-order mode.
\end{abstract}


\section{Introduction}
\IEEEPARstart{M}{ode}-division multiplexing increases the capacity of on-chip optical interconnects by using several guided modes of a multimode waveguide as independent channels \cite{li2019}. Sharp multimode bends are needed for compact routing, but the modes of a bent waveguide are shifted toward the outer sidewall and differ from those of the straight waveguide, resulting in excess loss and inter-mode crosstalk \cite{li2019}. Various structures have been proposed to solve this problem, including graded-index bends designed by transformation optics \cite{gabrielli2012}, subwavelength gratings \cite{wu2019}, modified Euler curves \cite{jiang2018}, mode converters between the straight and bent sections \cite{sun2017}, and corner reflectors \cite{wang2020}. More recently, the waveguide boundaries have been described by free-form, B\'ezier, or spline curves with many parameters, which are determined by numerical optimization with three-dimensional (3-D) finite-difference time-domain (FDTD) simulations in the loop \cite{sun2021,li2023,liao2024,zhang2024}. These designs achieve effective radii of a few micrometers. However, the parameters need to be optimized again when the radius, the width, or the number of modes changes \cite{wang2020}, and the optimized shapes give little physical insight.

For single-mode bends, simple design rules are available, such as a lateral offset at the junction between a straight and a curved waveguide to align the two mode fields \cite{kitoh1995} and a bend length chosen such that the modes excited at the two junctions interfere destructively \cite{melloni2003}. Euler bends with a linearly varying curvature remove the curvature discontinuity at the junctions \cite{cherchi2013,fujisawa2017}, and other curvature profiles have been derived to reduce the radiation and mode mismatch losses \cite{bahadori2019,tang2026}. For wide multimode waveguides carrying the fundamental mode, a variational analysis has recently shown that the curvature should be as smooth as possible, leading to smooth polynomial curvature profiles with a higher-order mode excitation below $-37$~dB at an effective radius of 16\um\ for a 1.6-$\mu$m-wide wire \cite{shi2026}. In these smooth bends, the light follows the local modes adiabatically, and the nonadiabatic coupling induced by the change of the curvature is reduced but not removed, which limits the radius.

Shortcuts to adiabaticity (STA) were developed in quantum control to speed up adiabatic processes \cite{gueryodelin2019}. In counter-diabatic (CD) driving, an auxiliary interaction is added to cancel the nonadiabatic coupling, so that the system follows the adiabatic states of a reference process at any speed \cite{berry2009}. Using the analogy between quantum systems and optical waveguides, the STA protocols have been applied to shorten mode-evolution couplers \cite{tseng2013} and waveguide junctions \cite{dellavalle2016}, and bending of the coupler axis was recently shown to realize CD driving in such couplers \cite{lee2026}. A recent theory of the nonadiabatic loss in bends of varying curvature also identified the CD term that cancels this loss, while leaving its realization by the waveguide geometry open \cite{karpov2026}.

In this Letter, we apply CD driving to the bend itself. We show that the nonadiabatic coupling between the two modes of a bend is canceled by a lateral displacement of the waveguide that follows the local curvature. The displacement is calculated directly from the local modes, and the resulting two-mode bends are verified by 3-D FDTD simulations on the silicon-on-insulator (SOI) platform.

\section{Counter-Diabatic Displacement}
\begin{figure}[!t]
\centering
\includegraphics[width=\columnwidth]{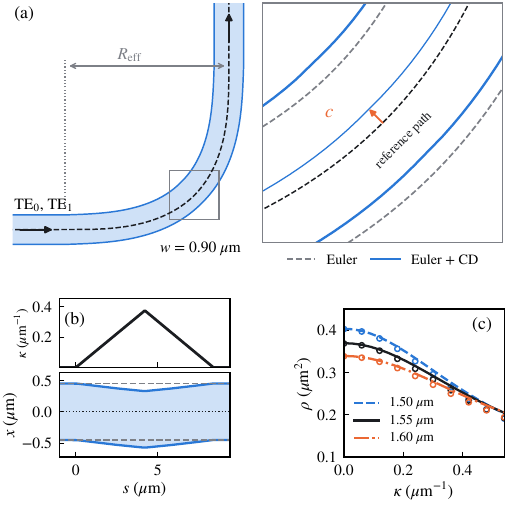}
\caption{(a) Two-mode bend with the CD displacement $c$ from the reference path (Euler reference, $R_{\rm eff}=5$\um). The inset compares the sidewalls with and without the displacement. (b) Curvature $\kappa$ of the reference path (top), and sidewalls of the Euler bend (dashed) and of the Euler bend with the CD displacement (solid) against $s$, with $x$ along the outward normal of the reference path (bottom). (c) Ratio $\rho$ of the 0.90-$\mu$m-wide SOI wire against the curvature at three wavelengths (lines) and $1/(\beta_0-\beta_1)^2$ from Eq.~(\ref{eq:scalar}) with the effective indices of the bent waveguide (symbols).}
\label{fig1}
\end{figure}

We consider a waveguide of constant width $w$ along a reference path with arc length $s$ and curvature $\kappa(s)$, as shown in Fig.~\ref{fig1}(a). The center of the waveguide is displaced from the path by $c(s)$ along the outward normal. At each $s$, the cross section is that of a uniformly bent waveguide with local modes $\psi_m(\kappa,c)$ and propagation constants $\beta_m$. Expanding the field in the local modes with amplitudes $a_m(s)$, the coupled local-mode equations read \cite{snyder1983}
\begin{equation}
\frac{da_m}{ds}=-i\beta_m a_m-\sum_{n\neq m}\left(G^{\kappa}_{mn}\frac{d\kappa}{ds}+G^{c}_{mn}\frac{dc}{ds}\right)a_n ,
\label{eq:cmt}
\end{equation}
where
\begin{equation}
G^{p}_{mn}=\left\langle \psi_m \middle| \frac{\partial \psi_n}{\partial p}\right\rangle ,\qquad p=\kappa,\,c .
\label{eq:G}
\end{equation}
The first term in the bracket is the nonadiabatic coupling induced by the change of the curvature. In adiabatic bends, this term is kept small by a slow variation of $\kappa$ \cite{chen2012}, which requires a long bend. The second term is the coupling induced by a lateral translation of the waveguide. For a symmetric cross section, both terms couple modes of opposite parity, so that one can be used to cancel the other. For a waveguide supporting the two modes $\psi_0$ and $\psi_1$, the coupling in Eq.~(\ref{eq:cmt}) vanishes at every position when
\begin{equation}
\frac{dc}{ds}=-\rho(\kappa)\frac{d\kappa}{ds},\qquad \rho=\frac{G^{\kappa}_{10}}{G^{c}_{10}},
\label{eq:rule}
\end{equation}
which is integrated to
\begin{equation}
c(\kappa)=-\int_0^{\kappa}\rho(\kappa')\,d\kappa' .
\label{eq:c}
\end{equation}
Here $\rho$ is evaluated at $c=0$, since a lateral translation moves the local modes rigidly and changes $\rho$ only to second order in $\kappa$. The displacement is thus a function of the local curvature only. Any curvature profile $\kappa(s)$ can be used as the reference, and within the two-mode description the light follows its local modes without transitions for any bend length. In the language of STA, the translation term $G^{c}_{mn}dc/ds$ in Eq.~(\ref{eq:cmt}) acts as the CD term that cancels the nonadiabatic coupling $G^{\kappa}_{mn}d\kappa/ds$ of the reference bend, in the same way as the axis bending does in a mode-evolution coupler \cite{lee2026}. Since $\rho$ is obtained from the modes of the cross section, no optimization is involved.

To see the physics behind $\rho$, we estimate it in the scalar paraxial approximation. Within the effective index method, the 3-D wire is reduced to a slab waveguide of width $w$ and core index $n_s$, where $n_s$ is the effective index of the silicon slab. By a conformal transformation, a bend of curvature $\kappa$ is equivalent to a straight waveguide with the index profile $n(x)(1+\kappa x)$, where $x$ is the transverse coordinate along the outward normal \cite{heiblum1975}. To first order in $\kappa$, the curvature thus adds a linear tilt to the index profile. Replacing $n(x)$ by $n_s$ in the tilt term, since the field is mostly in the core, the local modes satisfy $H\psi_m=\beta_m\psi_m$ with the paraxial operator
\begin{equation}
H=k_0n_s+\frac{1}{2k_0n_s}\left[\frac{d^2}{dx^2}+k_0^2\left(n^2(x)-n_s^2\right)\right]+k_0n_s\kappa x ,
\label{eq:H}
\end{equation}
where $k_0$ is the free-space wavenumber. The curvature enters $H$ only through the tilt, $\partial H/\partial\kappa=k_0n_sx$. A lateral translation, on the other hand, moves the modes rigidly, so that $\partial\psi_n/\partial c=-d\psi_n/dx$. Since only the second derivative in $H$ does not commute with $x$, we have $[H,x]=(k_0n_s)^{-1}d/dx$. Taking the matrix element of this commutator between the local modes gives $\langle\psi_m|d\psi_n/dx\rangle=k_0n_s(\beta_m-\beta_n)X_{mn}$. Together with first-order perturbation theory for the curvature, the two couplings become
\begin{equation}
\begin{aligned}
G^{\kappa}_{mn}&=\frac{\langle\psi_m|\partial H/\partial\kappa|\psi_n\rangle}{\beta_n-\beta_m}=\frac{k_0n_sX_{mn}}{\beta_n-\beta_m},\\
G^{c}_{mn}&=-\left\langle\psi_m\middle|\frac{d\psi_n}{dx}\right\rangle=k_0n_s(\beta_n-\beta_m)X_{mn},
\end{aligned}
\label{eq:Gc}
\end{equation}
where $X_{mn}=\langle\psi_m|x|\psi_n\rangle$. The curvature and the translation thus couple the modes through the same matrix element $X_{mn}$. Substituting Eq.~(\ref{eq:Gc}) into Eq.~(\ref{eq:rule}), $X_{mn}$ cancels, leading to
\begin{equation}
\rho\approx\frac{1}{(\beta_0-\beta_1)^2}\approx\frac{4k_0^2n_s^2w^4}{9\pi^4},
\label{eq:scalar}
\end{equation}
where the last expression assumes perfectly confined modes with transverse wavenumbers $(m+1)\pi/w$. Unlike $G^{\kappa}_{10}$ and $G^{c}_{10}$, Eq.~(\ref{eq:scalar}) requires only the propagation constants and not the mode profiles. For small $\kappa$, the displacement is $c\approx-\kappa(L_B/2\pi)^2$, where $L_B=2\pi/(\beta_0-\beta_1)$ is the beat length of the two modes. Since $\rho>0$, Eq.~(\ref{eq:c}) gives $c<0$, that is, the waveguide is displaced toward the center of curvature. From Eq.~(\ref{eq:scalar}), we can see two limits of the rule, the first being that for neighboring modes $m$ and $m+1$ the same derivation gives $\rho=1/(\beta_m-\beta_{m+1})^2$, which scales as $1/(2m+3)^2$ for perfectly confined modes, so that a single displacement cancels the coupling of one mode pair only. The rule is therefore exact for a two-mode bend, while higher-order pairs rely on the smoothness of the reference. The second limit follows from the size of the displacement. For small $\kappa$, Eqs.~(\ref{eq:c}) and (\ref{eq:scalar}) give $c\approx-\rho\kappa\approx-4k_0^2n_s^2w^4\kappa/(9\pi^4)$, so that the displacement relative to the width, $|c|/w$, grows as $w^3\kappa$. A large displacement tilts the waveguide with respect to the reference path by $dc/ds=-\rho\,d\kappa/ds$, which is included in Eq.~(\ref{eq:cmt}) only to first order, and it also drives the higher-order mode pairs more strongly. The rule is therefore restricted to narrow few-mode wires, where $|c|$ remains small compared with $w$. For the bends in this work, $|c|/w$ is below 0.17 and the tilt is below 4$^\circ$.

The rule also connects to known designs, since for a circular arc $\kappa$ jumps from zero to $1/R$ at the junction and Eq.~(\ref{eq:c}) gives a lateral step of $c(\kappa{=}1/R)=-\int_0^{1/R}\rho\,d\kappa'\approx-\rho(0)/R$ at the junctions, which corresponds to the lateral offset used to match the mode fields at the junctions of single-mode bends \cite{kitoh1995}. For an Euler reference, $c$ grows from zero with the curvature, as shown in Fig.~\ref{fig1}(b), so that the local modes at both ends coincide with the modes of the straight waveguides, as required for a shortcut.

\section{Design and Simulation Results}
We consider an SOI wire with a 220-nm-thick silicon core ($n=3.476$) of width $w=0.90$\um\ in silica ($n=1.444$) at a wavelength of 1.55\um. The wire guides the TE$_0$ and TE$_1$ modes with effective indices of 2.723 and 2.317, and a TE$_2$ mode close to cutoff with an effective index of 1.612. The local modes of the bent cross section are calculated with a full-vector finite-difference mode solver \cite{tidy3d} on a 10-nm grid, and $G^{\kappa}_{10}$ and $G^{c}_{10}$ are evaluated by finite differences. In Fig.~\ref{fig1}(c), we show the resulting $\rho$ against the curvature. At $\kappa=0$, $\rho=0.369\umm^2$, and it decreases to $0.204\umm^2$ at $\kappa=0.54\umm^{-1}$. Although Eq.~(\ref{eq:scalar}) is derived in the scalar paraxial approximation, $1/(\beta_0-\beta_1)^2$ calculated with the full-vector effective indices of the straight wire is $0.368\umm^2$, which agrees with $\rho$ to within 0.2\% at all three wavelengths, while the perfectly confined estimate gives $0.40\umm^2$ with $n_s=2.85$. With the effective indices of the bent waveguide, Eq.~(\ref{eq:scalar}) follows $\rho$ to within 6\% up to $\kappa=0.54\umm^{-1}$, as shown by the symbols in Fig.~\ref{fig1}(c). The decrease of $\rho$ with the curvature is therefore due to the increase of $\beta_0-\beta_1$ as the modes are confined by the outer sidewall.

We first design a 90$^\circ$ bend with an effective radius $R_{\rm eff}=5$\um, using an Euler curve as the reference. The bend length is 8.40\um\ and the maximum curvature is $0.373\umm^{-1}$. From Eq.~(\ref{eq:c}), the displacement reaches 122~nm at the apex, and the sidewalls are tilted by less than 1.9$^\circ$ with respect to the reference path. For comparison, we also consider the Euler bend without displacement, a circular bend, and a circular bend displaced by the step of 71~nm given by Eq.~(\ref{eq:c}) at both junctions.

The bends are simulated with the 3-D FDTD method \cite{oskooi2010}. The TE$_0$ or the TE$_1$ mode is launched in the input waveguide, and the power in each guided mode of the output waveguide is obtained by mode decomposition at 41 wavelengths between 1500 and 1600~nm. All bends are simulated on the same uniform grid of 15.6~nm.

\begin{figure*}[!t]
\centering
\includegraphics[width=\textwidth]{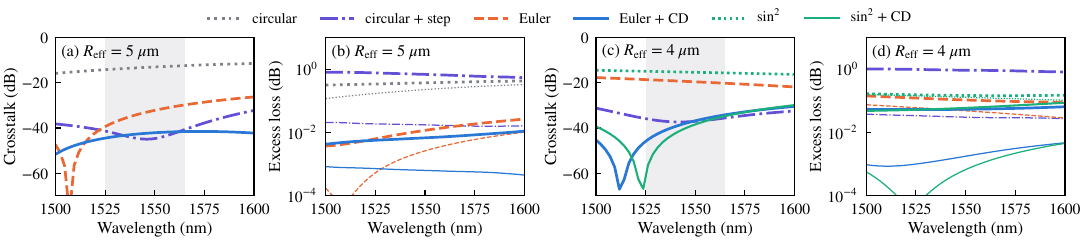}
\caption{Simulated (a), (c) crosstalk between the TE$_0$ and TE$_1$ modes and (b), (d) excess loss of the TE$_1$ (thick lines) and TE$_0$ (thin lines) modes against the wavelength for $R_{\rm eff}=5$\um\ and $R_{\rm eff}=4$\um. The shaded areas are the 1525--1565~nm band.}
\label{fig2}
\end{figure*}

In Fig.~\ref{fig2}(a), we show the crosstalk between the TE$_0$ and TE$_1$ modes. The crosstalk of the circular bend is $-11.4$~dB at its worst over the 100-nm band. The Euler bend shows $-32.2$~dB at 1550~nm, but the crosstalk increases to $-26.2$~dB at 1600~nm because the low value relies on an interference minimum near 1507~nm, as is typical of Euler bends \cite{shi2026}. With the CD displacement, the crosstalk is below $-41.4$~dB over the whole band, which is 15~dB lower than that of the Euler bend, and the power coupled into the TE$_2$ mode is below $-34.8$~dB. In Fig.~\ref{fig2}(b), we show the excess losses, where the Euler bend with the CD displacement has an excess loss below 0.001~dB for the TE$_0$ mode and below 0.012~dB for the TE$_1$ mode.

The circular bend with junction offsets deserves a comment. The step calculated from Eq.~(\ref{eq:c}) reduces the crosstalk at 1550~nm from $-12.9$~dB to $-44.7$~dB and the TE$_0$ loss from 0.23~dB to 0.017~dB, confirming that the junction offset is the abrupt limit of the rule, although the crosstalk increases to $-32.2$~dB at 1600~nm. However, the TE$_1$ mode loses 0.81~dB at its worst, because the abrupt step scatters the TE$_1$ mode into the TE$_2$ mode ($-9.1$~dB) and into radiation. The continuous displacement avoids this, and the TE$_1$ loss is reduced by nearly two orders of magnitude.

Next, we reduce the effective radius to 4\um, which is the radius of the optimized two-mode bend with the same width in \cite{zhang2024}. Here we use the Euler reference and a reference with $\sin^2$ curvature ramps over the two halves of the bend, for which $dc/ds$ vanishes at the junctions. The latter profile is within 1\% of the cubic smooth polynomial curvature of \cite{shi2026}. The bend lengths are 6.72\um\ and 6.84\um, the maximum curvatures are $0.466\umm^{-1}$ and $0.459\umm^{-1}$, and the displacement reaches 145~nm and 144~nm, respectively. As shown in Fig.~\ref{fig2}(c), the uncompensated Euler and $\sin^2$ bends have a crosstalk of $-17.6$~dB and $-14.4$~dB at their worst, indicating that a smooth curvature alone is not sufficient at this radius. With the CD displacement, the crosstalk at 1550~nm is $-36.8$~dB and $-38.4$~dB for the Euler and $\sin^2$ references, and it is below $-34.3$~dB and $-35.0$~dB over 1525--1565~nm and below $-30.4$~dB and $-29.8$~dB over 1500--1600~nm, respectively. In Fig.~\ref{fig2}(d), the excess loss of the TE$_0$ mode is below 0.005~dB. The excess loss of the TE$_1$ mode at 1550~nm is 0.054~dB and 0.060~dB with the Euler and $\sin^2$ references, compared with 0.11~dB for the uncompensated Euler bend and 0.94~dB for the circular bend with junction offsets. This loss is the limit of the present design at this radius. It could be attributed to the TE$_2$ mode, which is weakly guided in the 0.90-$\mu$m-wide wire and is not included in Eq.~(\ref{eq:rule}), since about 40\% of the lost power is found in the TE$_2$ mode at the output.

\begin{figure}[!t]
\centering
\includegraphics[width=\columnwidth]{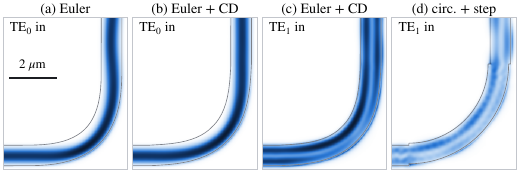}
\caption{Field intensity at 1550~nm in the mid-plane of the silicon layer for $R_{\rm eff}=4$\um\ with the TE$_0$ mode launched into (a) the Euler bend and (b) the Euler bend with the CD displacement, and with the TE$_1$ mode launched into (c) the Euler bend with the CD displacement and (d) the circular bend with junction offsets. Each panel is normalized to its maximum.}
\label{fig3}
\end{figure}

In Fig.~\ref{fig3}, we show the field intensity at 1550~nm for $R_{\rm eff}=4$\um. When the TE$_0$ mode is launched into the Euler bend, the field oscillates laterally in the output waveguide, because the TE$_1$ mode excited in the bend beats with the TE$_0$ mode. With the CD displacement, the TE$_0$ mode stays at the center of the output waveguide, and the TE$_1$ mode keeps its two-lobe profile. In the circular bend with junction offsets, the TE$_1$ mode is scattered at the junctions.

\begin{table}[!t]
\caption{Simulated Two-Mode Silicon Waveguide Bends}
\label{tab1}
\centering
\setlength{\tabcolsep}{3.5pt}
\begin{tabular}{@{}llcccc@{}}
\toprule
Ref. & Design method & $R_{\rm eff}$ & Loss & Crosstalk & Band \\
 & & ($\mu$m) & (dB) & (dB) & (nm) \\
\midrule
\cite{sun2017} & Mode converters, PSO & 10 & $<0.12$ & $<-23$ & 100 \\
\cite{wang2020} & Corner reflector, sweep & 7$^{\rm a}$ & $<0.18$ & $<-36$ & 420 \\
\cite{zhang2024} & Spline sidewalls, PSO & 4 & $<0.028$ & $<-36.1$ & 40 \\
This work & Euler + CD, Eq.~(\ref{eq:c}) & 5 & $<0.012$ & $<-41.4$ & 100 \\
This work & Euler + CD, Eq.~(\ref{eq:c}) & 4 & $<0.057$ & $<-34.3$ & 40 \\
This work & $\sin^2$ + CD, Eq.~(\ref{eq:c}) & 4 & $<0.067$ & $<-35.0$ & 40 \\
\bottomrule
\multicolumn{6}{@{}l}{\footnotesize PSO: particle swarm optimization. $^{\rm a}$Core width, without the tapers.}
\end{tabular}
\end{table}

In Table~\ref{tab1}, we compare the results with simulated two-mode bends in the literature. At $R_{\rm eff}=5$\um, the Euler bend with the CD displacement has the lowest loss and crosstalk over a 100-nm band. At $R_{\rm eff}=4$\um, the crosstalk over 1525--1565~nm is 1.1--1.7~dB higher and the TE$_1$ loss is about two times higher than those of the bend optimized by particle swarm optimization in \cite{zhang2024}, while the TE$_0$ loss is lower.

\section{Conclusion}
We have proposed a CD design of two-mode waveguide bends, in which a lateral displacement following the local curvature cancels the nonadiabatic coupling between the two modes. The displacement is given in closed form by the derivatives of the local modes, and the junction offset of a circular bend is recovered as its abrupt limit. For a 0.90-$\mu$m-wide SOI wire, an Euler bend with the CD displacement shows a crosstalk below $-41.4$~dB and an excess loss below 0.012~dB over 1500--1600~nm at an effective radius of 5\um\ in 3-D FDTD simulations. The design requires no numerical optimization and is applicable to other radii, bend angles, reference curves, and material platforms. The extension to more than two modes by adiabaticity engineering \cite{chung2022} will be the subject of future investigations.

\end{document}